\documentclass[a4paper,fleqn]{cas-sc}

\usepackage{amsmath,amssymb,amsthm,bm,graphicx,booktabs,multirow}

\usepackage{hyperref}
\usepackage{caption}
\usepackage{float}
\usepackage{microtype}
\usepackage[numbers]{natbib}
\newtheorem{proposition}{Proposition}
\newcommand{\F}{\mathbf F}
\newcommand{\C}{\mathbf C}
\newcommand{\Pk}{\mathbf P}
\newcommand{\I}{\mathbf I}

\newcommand{\cof}{\operatorname{cof}}
\newcommand{\tr}{\operatorname{tr}}
\newcommand{\softplus}{\operatorname{softplus}}

\def\tsc#1{\csdef{#1}{\textsc{\lowercase{#1}}\xspace}}
\tsc{WGM}
\tsc{QE}
\tsc{EP}
\tsc{PMS}
\tsc{BEC}
\tsc{DE}
\begin{document}
\let\WriteBookmarks\relax
\def\floatpagepagefraction{1}
\def\textpagefraction{.001}

\shorttitle{Polyconvex Quantum Constitutive Networks}

\shortauthors{A Rege}

\title [mode = title]{Polyconvex quantum constitutive networks: Physics-constrained learning of hyperelastic material behaviour}                      
%\tnotemark[1,2]

%\tnotetext[1]{This document is the results of the research
%   project funded by the National Science Foundation.}

%\tnotetext[2]{The second title footnote which is a longer text matter
%   to fill through the whole text width and overflow into
%   another line in the footnotes area of the first page.}

\author[1]{Ameya Rege}[orcid=0000-0001-9564-5482]

\cormark[1]

\fnmark[1]

\ead{ameya.rege@utwente.nl}

\ead[url]{https://people.utwente.nl/ameya.rege}

%\credit{Conceptualization of this study, Methodology, Software}

\affiliation[1]{organization={University of Twente},
    addressline={Department of Mechanics of Solids, Surfaces \& Systems}, 
    city={Enschede},
    % citysep={}, % Uncomment if no comma needed between city and postcode
    postcode={7500 AE}, 
    country={The Netherlands}}

\cortext[cor1]{Corresponding author}
%\cortext[cor2]{Principal corresponding author}

%\fntext[fn1]{This is the first author footnote. but is common to third
%  author as well.}
%\fntext[fn2]{Another author footnote, this is a very long footnote and
%  it should be a really long footnote. But this footnote is not yet
%  sufficiently long enough to make two lines of footnote text.}

%\nonumnote{This note has no numbers. In this work we demonstrate $a_b$
%  the formation Y\_1 of a new type of polariton on the interface
%  between a cuprous oxide slab and a polystyrene micro-sphere placed
%  on the slab.
%  }


\begin{abstract}
We introduce polyconvex quantum constitutive networks (QCNs), a framework for learning nonlinear hyperelastic material behaviour while satisfying constitutive admissibility conditions by construction. Expectation values of a parametrised two-qubit circuit are used to learn the positive curvatures of scalar energy potentials associated with the first and second invariants of the right Cauchy-Green tensor. Integration of these curvatures and a reference-state correction yield an objective, isotropic, nonnegative, and polyconvex stored-energy function with vanishing stress in the undeformed configuration, independently of the trained parameters. In contrast to formulations that learn coefficients of prescribed energy terms, the proposed architecture directly learns the deformation dependence of the constitutive response. Its performance is assessed against Treloar's multiaxial rubber measurements through simultaneous calibration, cross-mode predictive validation, and repeated
sparse-data experiments. Comparisons are made with classical hyperbolic-tangent and Fourier-feature representations sharing the same polyconvex energy construction. Bounded invariant encoding reduces the pooled calibration error from 0.168 to 0.069 MPa compared with raw encoding. With five or ten observations per loading mode, median out-of-sample errors of 0.097 and 0.082 MPa, respectively, are obtained across five data partitions. Cross-mode predictions are accurate in selected cases but remain sensitive to optimisation initialisation. These findings establish quantum-parametrised energy learning as a viable approach to mechanically admissible constitutive modelling, while classical alternatives remain competitive.
\end{abstract}

% \includegraphics{figs/grabs.pdf}

\begin{highlights}
\item Quantum circuits learn positive curvatures of hyperelastic energy potentials
\item Polyconvexity and a stress-free reference state are guaranteed by construction
\item Treloar data test multiaxial fitting, cross-mode prediction and sparse learning
\end{highlights}

% Keywords

\maketitle

\section{Introduction}\label{sec:intro}
How a solid responds to load depends on the material it is made of, and constitutive modelling supplies this information by relating stress to deformation, thus closing the governing equations of continuum mechanics. In finite elasticity, a hyperelastic material is characterised by a stored-energy density $W(\F)$, whose derivatives furnish the first Piola-Kirchhoff stress and the consistent material tangent. Accurate approximation of measured stress alone is insufficient to establish a useful constitutive law: the underlying energy must respect frame indifference, material symmetry, appropriate reference-state conditions and admissibility requirements, particularly when used outside the conditions represented by the measurements. For soft solids, elastomers and architected materials, conventional analytical energies offer physical interpretability and efficient evaluation but frequently impose limited functional flexibility. Data-driven constitutive representations seek to learn nonlinear response from experimental or computational observations while retaining mechanics-based structure \citep{tacc2024benchmarking,klawonn2026computational,bourdyot2026learning}. Constitutive artificial neural networks (CANNs) \citep{linka2021constitutive,linka2023new} helped establish the appeal of combining invariant-based energy representations with learnable functions and additional material descriptors. They are particularly attractive because they combine the flexibility of neural networks in representing complex nonlinear material responses with the physical structure of constitutive modelling. By incorporating continuum-mechanical principles directly into the network architecture, they enable the learning of interpretable stored-energy functions from experimental data while reducing reliance on predefined phenomenological constitutive forms. Their ability to describe multiaxial material behaviour with relatively few trainable parameters makes them especially promising for data-efficient constitutive modelling. More recent physics-constrained neural constitutive approaches have pursued increasingly explicit mathematical guarantees, including polyconvexity \citep{klein2022polyconvex}. The distinction between learning an arbitrary relation and constructing an admissible energy is particularly important in finite deformation. Convexity of $W$ directly in the deformation gradient is generally too restrictive, whereas polyconvexity expresses $W$ as a convex function of $\F$, $\cof\F$ and $J=\det\F$ \citep{ball1976convexity}. Polyconvexity implies quasiconvexity and rank-one convexity and, combined with additional hypotheses such as appropriate growth and coercivity, supports existence results in finite elasticity. Nevertheless, polyconvexity alone neither establishes uniqueness nor guarantees well-posedness of arbitrary boundary-value problems. An admissible data-driven constitutive model should distinguish such mathematical consequences from properties that can only be tested numerically.

Variational quantum circuits form a different class of parametrised nonlinear functions. Data-dependent rotations, trainable gates and measurements generate bounded expectation values whose spectral structure is governed by the data encoding \citep{schuld2021effect,cerezo2021variational}. Quantum circuits are differentiable and can therefore be incorporated into energy-based constitutive descriptions. However, the periodicity and boundedness of circuit expectation values do not themselves provide the nonnegativity, reference-state normalisation or convexity properties required of a stored-energy density. Further, because small quantum-circuit expectation values can be represented by compact classical trigonometric functions, the use of quantum parametrisation alone cannot substantiate a claim of numerical superiority. This motivates a different question: can a quantum feature map control the nonlinear shape of a hyperelastic energy while the mechanical admissibility of that energy remains guaranteed independently of the learned parameters? We address this question by developing a polyconvex quantum constitutive network (QCN) based on the curvature of scalar stored-energy potentials. Instead of placing quantum outputs directly in the energy or using them only as coefficients of a prescribed list of strain-energy terms, we let the quantum circuit parametrise positive second derivatives of two scalar potentials. Integrating these curvatures constructs convex, nondecreasing functions of the deformation invariants. A reference-state correction then produces an objective, isotropic, nonnegative and polyconvex stored energy with vanishing reference stress. The quantum circuit influences the deformation dependence of the energy, while the mathematical admissibility follows from its surrounding construction. The  proposed model is examined using the multiaxial natural-rubber measurements of Treloar. We consider uniaxial tension, pure shear, and equibiaxial tension. Beyond a simultaneous fit, we perform validation by the approach of leaving one loading-mode out to assess transfer between loading conditions. We also investigate fitting with five and ten measured points per mode over five reproducible partitions. Raw and bounded invariant encodings, optional curvature regularisation, classical hyperbolic-tangent and Fourier-feature networks, and a two-parameter Mooney-Rivlin model provide controlled points of comparison. Particular attention is given to the difference between a selected best-training-loss fit and the distribution of predictions across independent initialisations. The primary contribution is a mechanically admissible deformation-dependent quantum energy representation, and the experimental study tests how useful that representation is in comparison with compact classical alternatives.

\section{Hyperelastic framework and admissibility conditions}\label{sec:prelim}
\subsection{Kinematics, constitutive stress and material tangent}
Let $\F$ denote the deformation gradient, with $J=\det\F>0$. The right Cauchy-Green strain tensor is given by $\C=\F^{\mathsf T}\F$, and $\cof\F=J\F^{-\mathsf T}$ is the cofactor of the deformation gradient. The stored-energy density $W(\F)$ is defined per unit reference volume. The first Piola-Kirchhoff stress and corresponding fourth-order material tangent are
\begin{equation}\label{eq:PC}
\Pk=\frac{\partial W}{\partial\F},\qquad
\mathbb C=\frac{\partial^2 W}{\partial\F\,\partial\F},\qquad
C_{ijkl}=\frac{\partial^2W}{\partial F_{ij}\partial F_{kl}}.
\end{equation}
For a twice continuously differentiable potential, equality of mixed second derivatives gives $C_{ijkl}=C_{klij}$. 

\subsection{Mechanical admissibility and polyconvexity}
Material frame indifference and isotropy require $W(\mathbf Q\F)=W(\F)$ and $W(\F\mathbf Q)=W(\F)$, respectively, for any proper orthogonal tensor $\mathbf Q$ satisfying $\mathbf Q^{\mathsf T}\mathbf Q=\I$ and $\det\mathbf Q=1$. We also require $W(\I)=0$, $\Pk(\I)=\mathbf0$ and $W(\F)\geq0$ for orientation-preserving deformations. A hyperelastic stored-energy density is polyconvex if it admits the representation
\begin{equation}\label{eq:polyconvex}
W(\F)=\mathcal P(\F,\cof\F,J)
\end{equation}
for a function $\mathcal P$ convex in its independent tensor and scalar arguments. For $W\in C^2$, polyconvexity implies the non-negative rank-one curvature condition
\begin{equation}\label{eq:LH}
(\bm a\otimes\bm n):\mathbb C:(\bm a\otimes\bm n)\geq0
\quad\text{for all }\bm a,\bm n\in\mathbb R^3.
\end{equation}
It does not establish strict ellipticity, uniqueness or the existence of solutions to every boundary-value problem without further hypotheses. Numerical evaluation of rank-one curvatures in this work is therefore diagnostic and not used as a proof of polyconvexity.

\subsection{Invariant-based representation}
The first two principal invariants of $\C$ are
\begin{equation}\label{eq:invariants}
\mathrm{I}_{\C}=\tr\C,\qquad \mathrm{II}_{\C}=\frac12\big[(\tr\C)^2-\tr(\C^2)\big],\qquad J=\det\F.
\end{equation}
They satisfy $\mathrm{I}_{\C}=\F:\F$ and $\mathrm{II}_{\C}=(\cof\F):(\cof\F)$. We use the scalar arguments
\begin{equation}\label{eq:scalarargs}
s_1=\mathrm{I}_{\C},\qquad s_2=\sqrt{\mathrm{II}_{\C}},\qquad
s_{1,0}=3,\quad s_{2,0}=\sqrt3,
\end{equation}
where $s_{i,0}$ denote the reference-state values. By the arithmetic--geometric mean inequality for the principal stretches,
\begin{equation}\label{eq:amgm}
\mathrm{I}_{\C}\geq3J^{2/3},\qquad \sqrt{\mathrm{II}_{\C}}\geq\sqrt3\,J^{2/3}.
\end{equation}
The modified isochoric invariants $\bar{\mathrm{I}}_{\C}=J^{-2/3}\mathrm{I}_{\C}$ and $\bar{\mathrm{II}}_{\C}=J^{-4/3}\mathrm{II}_{\C}$ are useful to describe the separation of distortion and dilatation. The present energy construction uses the unmodified arguments $s_1$ and $s_2$ together with explicit $J$-dependent corrections that ensure reference-state consistency and polyconvexity.

\subsection{Nominal stress under incompressible multiaxial loading}
The Treloar measurements are modelled as approximately incompressible and isotropic, with $J=1$. Let $W_1=\partial W/\partial \mathrm{I}_{\C}$ and $W_2=\partial W/\partial \mathrm{II}_{\C}$ evaluated along the incompressible deformation paths. After eliminating the pressure from the traction-free directions, the nominal stress along the loading direction is
\begin{equation}\label{eq:nominal}
\begin{aligned}
P_{\mathrm{UT}}(\lambda)&=2(\lambda-\lambda^{-2})\big(W_1+\lambda^{-1}W_2\big),\\
P_{\mathrm{PS}}(\lambda)&=2(\lambda-\lambda^{-3})\big(W_1+W_2\big),\\
P_{\mathrm{ET}}(\lambda)&=2(\lambda-\lambda^{-5})\big(W_1+\lambda^2W_2\big).
\end{aligned}
\end{equation}
The corresponding deformation gradients are $\F_{\mathrm{UT}}=\operatorname{diag}(\lambda,\lambda^{-1/2},\lambda^{-1/2})$, $\F_{\mathrm{PS}}=\operatorname{diag}(\lambda,1,\lambda^{-1})$, and $\F_{\mathrm{ET}}=\operatorname{diag}(\lambda,\lambda,\lambda^{-2})$. Thus the observable nominal stresses can be compared directly with the experimental data without reconstructing an energy from noisy stress measurements.

\section{Polyconvex quantum constitutive network}\label{sec:method}

\begin{figure}[pos=htbp]
    \centering
    \includegraphics[width=\linewidth]{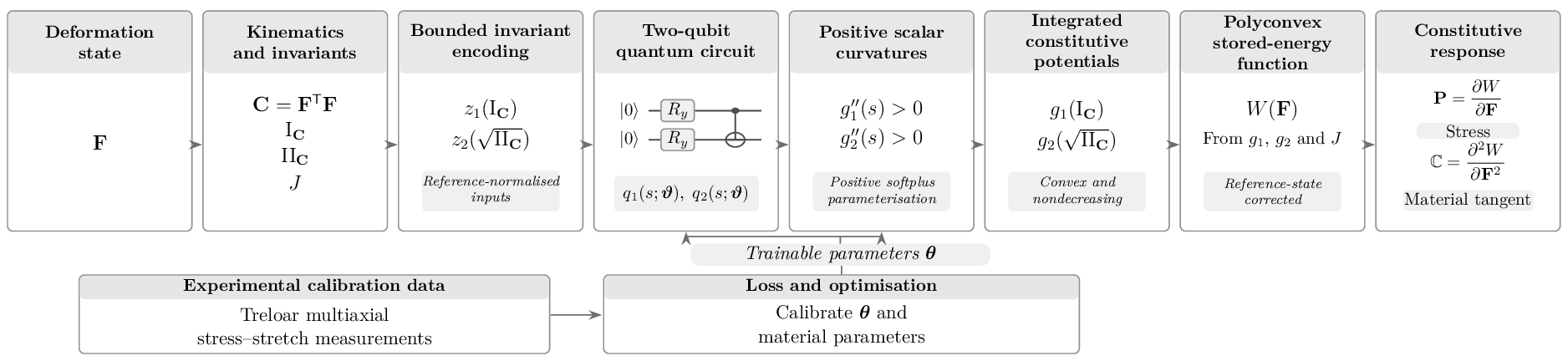}
    \caption{Architecture of the proposed polyconvex quantum
    constitutive network (QCN). Invariant-based quantum feature
    maps parametrise strictly positive scalar curvatures, whose
    integration yields convex and nondecreasing energy functions.
    The resulting polyconvex stored-energy function provides
    the stress and material tangent through differentiation.
    The lower branch illustrates the calibration of the
    trainable parameters against Treloar's multiaxial
    experimental data.}
    \label{fig:qcn_architecture}
\end{figure}

The proposed polyconvex quantum constitutive network (QCN)
integrates parameterised quantum circuits into an invariant-based
hyperelastic constitutive framework. The central idea is to
exploit the expressive capability of quantum feature maps to
learn the curvatures of scalar energy functions, while embedding
the mathematical requirements for polyconvexity directly into
the constitutive architecture. This separation between feature
representation and mechanical admissibility allows the quantum
circuits to generate flexible nonlinear representations without
requiring the circuits themselves to satisfy convexity or
monotonicity constraints. The overall architecture of the proposed QCN is illustrated in
Fig.~\ref{fig:qcn_architecture}. Starting from the deformation
gradient $\mathbf{F}$, the relevant invariant measures are
evaluated and encoded into parameterised quantum circuits.
The resulting quantum expectation values are subsequently
transformed into strictly positive scalar curvatures, which,
upon integration with positive initial slopes, yield convex
and nondecreasing scalar energy functions. These functions
are combined with appropriate volumetric and reference-state
correction terms to construct a polyconvex stored-energy
function. The corresponding stress and material tangent are
obtained through differentiation of the stored-energy
function with respect to the deformation gradient. The
trainable parameters of the network are identified through
optimisation against experimental stress-stretch measurements. In the following section, we detail each step.

\subsection{Quantum feature maps and invariant encoding}
The feature map uses two qubits initially in $\lvert00\rangle$. Single-qubit rotations about the Pauli-$Y$ axis are defined by 

\begin{equation}
R_y(\phi)=\exp(-\mathrm i\phi Y/2),
\end{equation}
where 
\begin{equation}
Y=\left(\begin{matrix}0&-\mathrm i\\ \mathrm i&0\end{matrix}\right). 
\end{equation}
The second Pauli operator needed for measurement is $Z=\operatorname{diag}(1,-1)$; $I_{\mathrm q}$ denotes the single-qubit identity operator. A controlled-NOT operation couples the qubits. With four trainable rotation angles $\bm\vartheta=(\vartheta_1,\vartheta_2,\vartheta_3,\vartheta_4)^{\mathsf T}$, the measured real-valued features are
\begin{equation}\label{eq:qfeatures}
q_1(s;\bm\vartheta)=\langle\psi\lvert Z\otimes I_{\mathrm q}\rvert\psi\rangle,\qquad
q_2(s;\bm\vartheta)=\langle\psi\lvert I_{\mathrm q}\otimes Z\rvert\psi\rangle,
\qquad |q_j|\leq1.
\end{equation}
For the $R_y$ - CNOT - $R_y$ circuit used in the numerical study, these expectation values can be evaluated exactly as
\begin{equation}\label{eq:qanalytic}
\begin{aligned}
q_1(s)&=\cos\vartheta_3\cos a-\sin\vartheta_3\sin a\sin b,\\
q_2(s)&=\cos\vartheta_4\cos a\cos b-\sin\vartheta_4\sin b,
\end{aligned}
\qquad a=0.40z(s)+\vartheta_1,\quad b=0.65z(s)+0.2+\vartheta_2.
\end{equation}
The first output controls the scalar potential associated with $s_1=\mathrm{I}_{\C}$ and the second the potential associated with $s_2=\sqrt{\mathrm{II}_{\C}}$. The raw variant uses $z(s)=s$. To reduce the number of circuit oscillations over the experimentally accessed invariant range, the reference-normalised variant uses
\begin{equation}\label{eq:encoding}
z_i(s)=\gamma\frac{s-s_{i,0}}{s+s_{i,0}},\qquad \gamma=3,
\end{equation}
with $s_{i,0}$ from \eqref{eq:scalarargs}. This bounded transformation does not itself impose polyconvexity; it modifies only the trainable scalar feature functions. We use the same input transformation for the matched classical networks. Because the two-qubit observables have explicit trigonometric representations, the results must not be interpreted as demonstrating a function class inaccessible to classical computation.

\subsection{Learning scalar constitutive curvatures}
We define two scalar functions $g_i(s)$ on $s\geq0$. Rather than allowing their values to vary unconstrained, their derivatives are constructed from strictly positive curvature functions,
\begin{equation}\label{eq:curvature}
g_i''(s;\bm\theta)=A_i\,\softplus\big(\beta_i+\alpha_i q_i(s;\bm\vartheta)\big)>0,
\qquad \softplus(v)=\ln(1+e^v),\qquad A_i>0.
\end{equation}
With positive initial slopes $b_i>0$, integration gives
\begin{equation}\label{eq:integrated}
\begin{aligned}
g_i'(s)&=b_i+\int_0^s g_i''(t)\,\mathrm dt,\\
g_i(s)-g_i(s_0)&=b_i(s-s_0)+\int_0^s(s-t)g_i''(t)\,\mathrm dt
 -\int_0^{s_0}(s_0-t)g_i''(t)\,\mathrm dt.
\end{aligned}
\end{equation}
Consequently $g_i$ is convex and nondecreasing for every parameter choice, irrespective of whether the circuit features oscillate. The implementation parametrises $b_i=\exp(\rho_i)$ and $A_i=\exp(\eta_i)$ using log-parameters and trains the biases $\beta_i$ and gains $\alpha_i$ alongside the four circuit rotations. Thus $\bm\theta$ contains twelve trainable scalar parameters. The input-dependent positive curvature, rather than a fixed expansion in prescribed energy basis functions, provides the constitutive flexibility of the model.

\subsection{Polyconvex stored-energy construction}
For $s_1=\mathrm{I}_{\C}$ and $s_2=\sqrt{\mathrm{II}_{\C}}$, the energy is defined by
\begin{equation}\label{eq:Wnew}
\begin{aligned}
W(\F;\bm\theta)={}&g_1(\mathrm{I}_{\C})-g_1(3)-3g_1'(3)(J^{2/3}-1)\\
&+g_2(\sqrt{\mathrm{II}_{\C}})-g_2(\sqrt3)-\sqrt3\,g_2'(\sqrt3)(J^{2/3}-1)\\
&+\kappa\,(J-\ln J-1),\qquad \kappa>0.
\end{aligned}
\end{equation}
The constants and $J^{2/3}$ corrections normalise the energy and its first derivative at the undeformed state. The last term provides a convex volumetric contribution and diverges as $J\to0^+$. 

\begin{proposition}\label{prop:main}
For any choice of trainable parameters $\bm\theta$ defining positive initial slopes and positive scalar curvatures, the stored-energy function in \eqref{eq:Wnew} satisfies material frame indifference, isotropy, nonnegativity, $W(\I)=0$ and $\Pk(\I)=\mathbf0$ for every $\F$ with $J>0$. The energy is polyconvex with respect to $\F$. Wherever its second derivatives are continuous, the corresponding fourth-order tangent has major symmetry and satisfies the Legendre-Hadamard condition.
\end{proposition}
\begin{proof}
Objectivity and isotropy follow from the dependence on the principal invariants $\mathrm{I}_{\C}$, $\mathrm{II}_{\C}$ and $J$. By construction $g_i$ are convex and nondecreasing. Therefore $\F\mapsto g_1(\F:\F)$ is convex in $\F$; likewise, regarding $\cof\F$ as an independent argument, $\cof\F\mapsto g_2(\sqrt{(\cof\F):(\cof\F)})$ is convex in $\cof\F$. Since $g_1'(3)$ and $g_2'(\sqrt3)$ are nonnegative, their negative multiples of $J^{2/3}$ are convex for $J>0$. Finally $J\mapsto\kappa(J-\ln J-1)$ is convex. The sum is therefore convex in the independent arguments $(\F,\cof\F,J)$ and hence polyconvex. Convexity of $g_1$ and $g_2$ gives the supporting-line inequalities 
\begin{equation}
    g_1(\mathrm{I}_{\C})-g_1(3)\geq g_1'(3)(\mathrm{I}_{\C}-3) \qquad \text{and} \qquad g_2(\sqrt{\mathrm{II}_{\C}})-g_2(\sqrt3)\geq g_2'(\sqrt3)(\sqrt{\mathrm{II}_{\C}}-\sqrt3)
\end{equation}

\noindent Substitution into \eqref{eq:Wnew}, together with \eqref{eq:amgm}, yields

\begin{equation}
W(\F)\geq g_1'(3)(\mathrm{I}_{\C}-3J^{2/3})+g_2'(\sqrt3)(\sqrt{\mathrm{II}_{\C}}-\sqrt3 J^{2/3})+\kappa(J-\ln J-1)\geq0.
\end{equation}
Every contribution in \eqref{eq:Wnew} vanishes at $\F=\I$. Because the reference state is an interior global minimum of a differentiable energy on the orientation-preserving domain, $\Pk(\I)=\mathbf0$. Smoothness gives major symmetry of $\mathbb C$; polyconvexity implies rank-one convexity and the corresponding non-negative Legendre-Hadamard quadratic form.
\end{proof}

\subsection{Stress derivatives and numerical evaluation}
At $J=1$, the first and second invariant derivatives of \eqref{eq:Wnew} simplify to
\begin{equation}\label{eq:derivativeW}
W_1=g_1'(\mathrm{I}_{\mathbf{C}}),\qquad W_2=\frac{g_2'(\sqrt{\mathrm{II}_{\mathbf{C}}})}{2\sqrt{\mathrm{II}_{\mathbf{C}}}}.
\end{equation}
Equations \eqref{eq:nominal} and \eqref{eq:derivativeW} determine the experimental stress predictions. The one-dimensional integrals defining $g_i'$ are evaluated by Gauss-Legendre quadrature. The reported paper-profile runs use 128 quadrature points; a convergence check compares results at 128, 256 and 512 points. For numerical admissibility diagnostics, the energy is differentiated with respect to the components of $\F$ using central differences, and rank-one energy curvatures are sampled. 

\section{Experimental data and numerical methodology}\label{sec:protocol}
\begin{figure}[pos=htbp]
\centering
\includegraphics[width=0.5\linewidth]{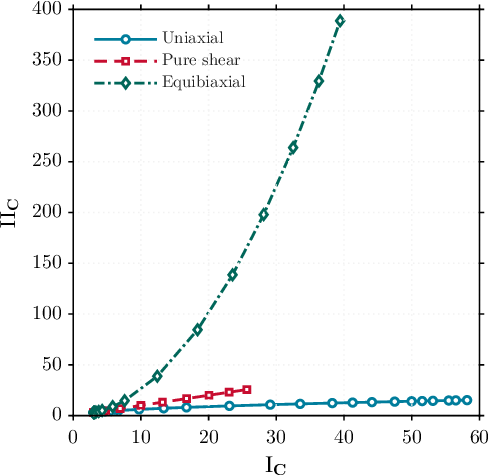}
\caption{Experimental deformation paths of the Treloar dataset in the plane of the first and second principal invariants of the right Cauchy-Green tensor. The trajectories correspond to incompressible uniaxial tension, pure shear, and equibiaxial tension.}
\label{fig:invariantPaths}
\end{figure}

The dataset used comprises of Treloar's nominal stress-stretch measurements on rubber \citep{treloar1944stress}: 25 uniaxial, 14 pure-shear, and 17 equibiaxial observations. Figure~\ref{fig:invariantPaths} locates the measured deformation paths in the $(\mathrm{I}_{\mathbf{C}},\mathrm{II}_{\mathbf{C}})$ plane and illustrates which invariant regions are covered by each loading mode.

For each loading mode $k$ with training observations $\mathcal T_k$, the residual scale $S_k$ is determined from training stresses only,\begin{equation}\label{eq:scale} S_k=\max\left\{\left[\frac{1}{|\mathcal T_k|}\sum_{i\in\mathcal T_k}(P_{k,i}^{\mathrm{exp}})^2\right]^{1/2},\;0.05\,\mathrm{MPa}\right\}.\end{equation} The training objective is
\begin{equation}\label{eq:loss}
\mathcal L=\frac1{N_{\mathrm{active}}}\sum_{k:|\mathcal T_k|>0}\frac1{|\mathcal T_k|}
\sum_{i\in\mathcal T_k}\left[\frac{P_k^{\mathrm{model}}(\lambda_i)-P_{k,i}^{\mathrm{exp}}}{S_k}\right]^2
+\eta_{\mathrm p}\|\bm\theta\|_2^2+\eta_{\mathrm s}\mathcal R.
\end{equation}
Here $\eta_{\mathrm p}=10^{-7}$ is the parameter penalty used in the study. The optional smoothness term $\mathcal R$ penalises variations of the logarithm of the positive learned curvature over the scalar invariant intervals actually visited by the training deformations. Its weight is chosen using an inner training-only validation split from $\{0,10^{-8},10^{-7},10^{-6},10^{-5}\}$, without consulting withheld mode data. 

Training uses MATLAB's derivative-free Nelder-Mead optimiser with ten independent initialisations, up to 15,000 function evaluations and 12,000 iterations per start. In the simultaneous all-mode experiment, the same 56 experimental observations are both fitted and evaluated; the corresponding metrics measure calibration quality, not independent prediction. In cross-mode experiments one entire mode is omitted from training, and its observations are used only for assessment. In sparse experiments either five or ten measurements are fitted per mode, the remaining observations are held out, and the procedure is repeated over five reproducible splits (one evenly spaced and four independently sampled interiors, with endpoints retained). The datasets and partitions are identical for all compared architectures within a scenario.
Results include nominal-stress RMSE in MPa on experimental measurements. We report both training-loss-selected runs and distributions over initialisations wherever available. The latter are particularly important because two parameters yielding similar training errors can produce different predictions in deformation regions not covered by training data. We additionally examine $g_i'$ and $g_i''$ over the relevant invariant ranges to identify oscillatory or poorly determined constitutive contributions.

\begin{figure}[pos=htbp]
\centering
\includegraphics[width=\linewidth]{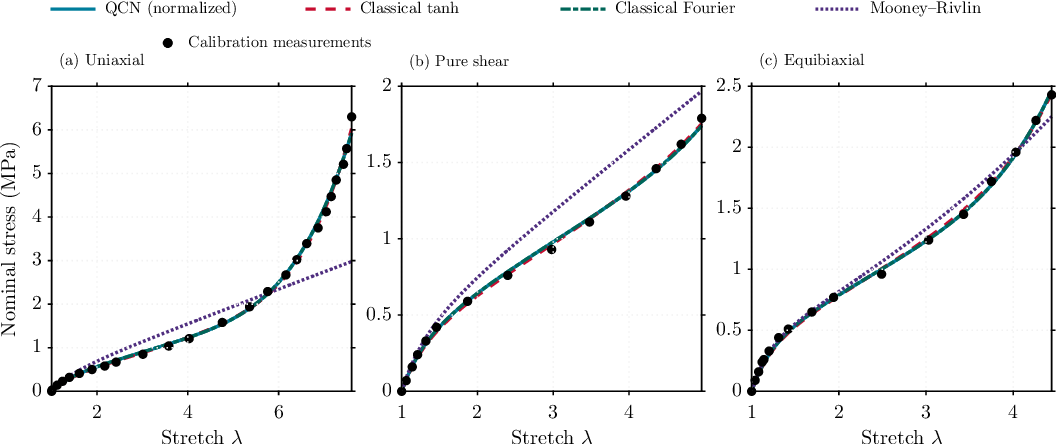}
\caption{Simultaneous calibration against Treloar's uniaxial, pure-shear and equibiaxial nominal stress-stretch data. Solid and patterned lines show the predictions of the training-loss-selected constitutive models; filled markers denote experimental measurements. All 56 observations were used in calibration, so these curves assess fit quality rather than out-of-sample prediction.}
\label{fig:allmodes}
\end{figure}

\begin{table}[ht]
\centering\caption{Simultaneous calibration of all three Treloar loading modes. The reported pooled RMSE is evaluated on the same 56 measurements used for fitting.}\label{tab:allmodes}
\begin{tabular}{lc}\toprule
Model & Pooled stress RMSE (MPa)\\\midrule
QCN, raw encoding & 0.1677\\
QCN, normalised encoding & 0.0690\\
QCN, normalised and smoothness controlled & 0.1876\\
Classical tanh, normalised & 0.0560\\
Classical Fourier, normalised & 0.0696\\
Classical tanh, raw & 0.0499\\
Classical Fourier, raw & 0.0493\\
Mooney--Rivlin & 0.7912\\\bottomrule\end{tabular}
\end{table}

\section{Results and experimental validation}\label{sec:results}
The first test fits all three stress-stretch curves simultaneously. Table \ref{tab:allmodes} summarises the pooled RMSE across all 56 observations. The raw QCN achieves 0.168 MPa, while the bounded reference-normalised encoding reduces the error to 0.069 MPa, a reduction of about 59\%. The normalised result is comparable to the normalised classical Fourier comparator (0.070 MPa), although the classical tanh network achieves a lower error (0.056 MPa). The best raw classical Fourier and tanh fits have errors of 0.049 and 0.050 MPa, respectively. The normalised-smooth QCN in the supplied current results yields 0.188 MPa and is not an improvement over the unregularised normalised QCN. These comparisons show that the quantum formulation captures the nonlinear rubber response but do not support a blanket claim of greater fitting accuracy than classical feature maps.
As shown in Fig.~\ref{fig:allmodes}, the improved normalised QCN follows the pronounced uniaxial stiffening as well as the different stress levels of the pure shear and equibiaxial tests. The raw QCN retains visible localized changes in slope at large uniaxial stretches. The difference between raw and bounded encodings therefore appears in both accuracy and constitutive smoothness, even though the polyconvexity guarantee holds for both. The improvement cannot by itself be attributed to quantum computation, as the input transformation also changes the conditioning of classical features.

\begin{figure}[pos=htbp]
\centering
\includegraphics[width=\linewidth]{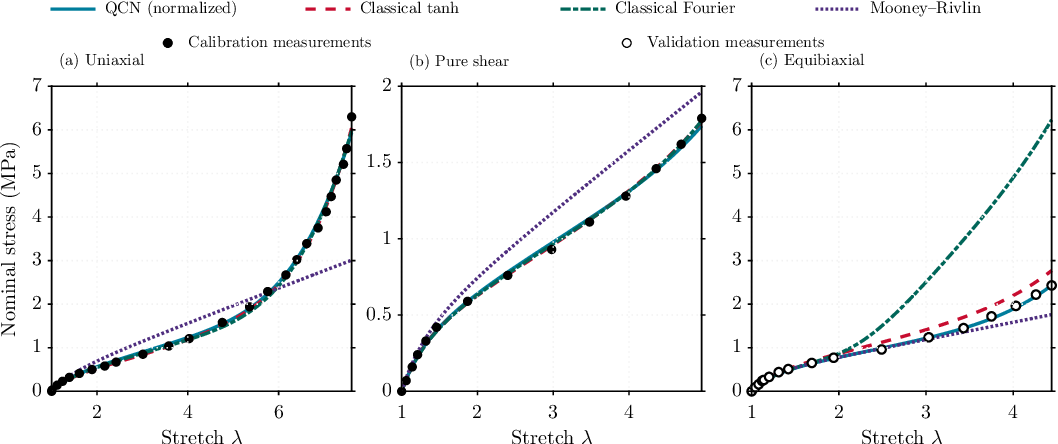}
\caption{Cross-mode validation with equibiaxial tension excluded from calibration. The QCN and classical models are fitted to uniaxial tension and pure shear only (filled experimental markers); open equibiaxial markers denote independent excluded measurements. Curves correspond to models selected by training loss, not by excluded-mode error.}
\label{fig:predictET}
\end{figure}

\begin{figure}[pos=htbp]
\centering
\includegraphics[width=\linewidth]{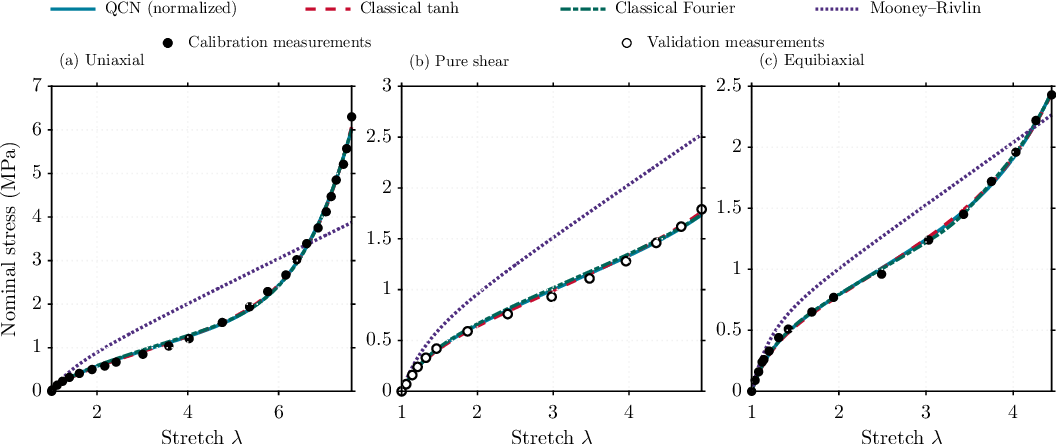}
\caption{Additional cross-mode validation with pure shear excluded. Uniaxial and equibiaxial measurements (filled markers) are used for calibration, whereas the complete pure-shear dataset (open markers) is used only for evaluation. The three panels display the nominal response under all loading modes.}
\label{fig:predictPS}
\end{figure}

\begin{figure}[pos=htbp]
\centering
\includegraphics[width=\linewidth]{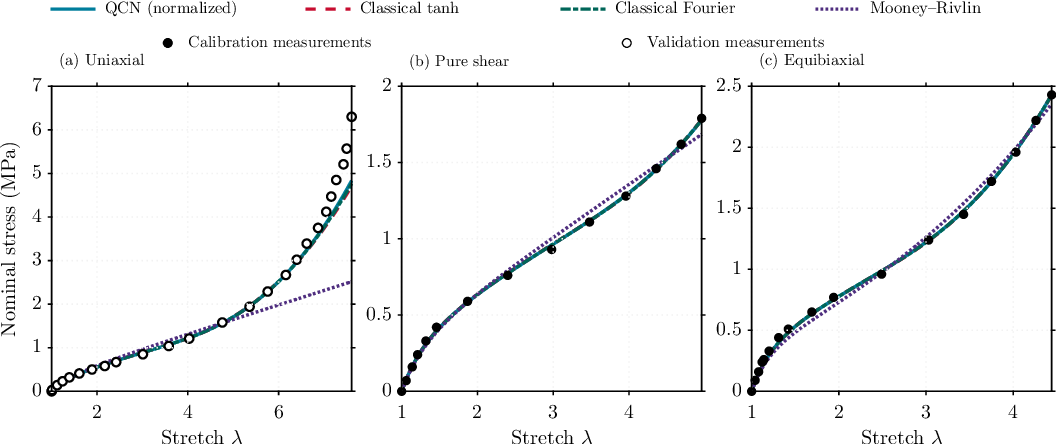}
\caption{Cross-mode validation with uniaxial tension excluded from calibration. Equibiaxial and pure-shear observations (filled markers) determine the constitutive parameters; the complete uniaxial response (open markers) is predicted without additional calibration. Strong stiffening at the largest uniaxial stretches is difficult to reproduce from the other two modes.}
\label{fig:predictUT}
\end{figure}

\begin{figure}[pos=htbp]
\centering
\includegraphics[width=0.84\linewidth]{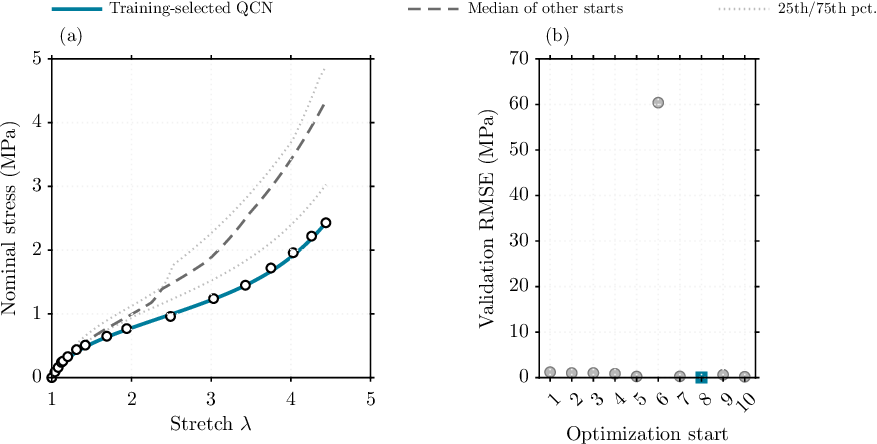}

\caption{Sensitivity of cross-mode predictions for equibiaxial
tension to optimization initialization for the normalized QCN.
(a) Predicted nominal stress-stretch response of the model
selected by the minimum training objective, compared with
the pointwise median and 25th-75th percentiles of predictions
obtained from alternative optimization starts. Open symbols
represent experimental measurements reserved for validation.
(b) Validation RMSE for each optimization start, with the
training-selected solution highlighted. The observed variability
reflects sensitivity to initialization and should not be
interpreted as a statistical prediction interval.}

\label{fig:multistartET}
\end{figure}

To investigate extrapolation across deformation paths, complete measurements of one mode are excluded during identification. Figures~\ref{fig:predictET},~\ref{fig:predictPS}, and ~\ref{fig:predictUT}  show the excluded equibiaxial, pure shear, and uniaxial cases, respectively. Table \ref{tab:crossmode} reports errors of the selected models on the respective withheld modes. The normalised QCN predicts equibiaxial tension from uniaxial and pure-shear training with an RMSE of 0.0277 MPa, substantially below the errors of the normalised tanh and Fourier comparators in that selected run. When pure shear is withheld, the normalised QCN, tanh and Fourier controls achieve 0.0305, 0.0270 and 0.0384 MPa. When uniaxial tension is withheld, the normalised QCN gives 0.4125 MPa, comparable to the normalised classical alternatives, but all networks underestimate the sharp high-stretch strengthening not represented in the remaining two loading paths. These results establish the possibility of accurate cross-mode prediction with the quantum construction. However, the distribution of outcomes across ten independent starts is considerably broader than the selected prediction. For example, the normalised QCN selected equibiaxial RMSE is 0.0277 MPa, whereas its median across starts is 0.695 MPa. This discrepancy suggests practical non-identifiability of learned invariant contributions, sensitivity to the training landscape, or both. It limits any claim that the observed selected cross-mode advantage is robust. The excluded uniaxial case further demonstrates that response at very high stretches cannot be reliably reconstructed from the narrower invariant regions visited by the other modes.
Figure~\ref{fig:multistartET} shows the selected and unselected QCN training-start predictions for the withheld equibiaxial data. The complementary pure-shear and uniaxial predictions are supplied in Appendix~\ref{app:crossmodeFigures}.
\begin{table}[ht]
\centering\caption{Withheld-mode nominal-stress prediction errors (MPa). Each row trains only on the other two complete loading modes. Values are for runs selected by training loss, not by withheld-mode RMSE.}\label{tab:crossmode}
\resizebox{\linewidth}{!}{%
\begin{tabular}{lcccc}\toprule
Withheld mode & QCN norm. & QCN smooth & Classical tanh norm. & Classical Fourier norm.\\\midrule
Equibiaxial (UT+PS training) & 0.0277 & 0.9517 & 0.1647 & 1.6791\\
Pure shear (UT+ET training) & 0.0305 & 0.0854 & 0.0270 & 0.0384\\
Uniaxial (ET+PS training) & 0.4125 & 1.0749 & 0.4565 & 0.4368\\\bottomrule\end{tabular}}
\end{table}

To study data efficiency, the networks are fitted to five or ten measurements per mode and evaluated on the remaining stresses. Five reproducible splits are examined at each training density. Table \ref{tab:sparse} reports the median pooled excluded-point RMSE across splits. With five training points per mode, normalised QCN yields 0.0971 MPa, compared with 0.3828 MPa for raw QCN, 0.0911 MPa for normalised classical tanh and 0.0905 MPa for raw classical Fourier. With ten points per mode, the corresponding normalised QCN error is 0.0818 MPa, again much lower than raw QCN (0.2626 MPa) and comparable to the classical alternatives. The normalised smoothness-controlled model gives nearly identical median errors to normalised QCN in these repeated sparse experiments.
\begin{table}[ht]
\centering\caption{Median excluded-point pooled stress RMSE (MPa) across five sparse training splits. Each split fits either five or ten experimental measurements per loading mode; the remaining measurements are excluded.}\label{tab:sparse}
\begin{tabular}{lcc}\toprule
Model & Five points per mode & Ten points per mode\\\midrule
QCN raw & 0.3828 & 0.2626\\
QCN normalised & 0.0971 & 0.0818\\
QCN normalised + smoothness & 0.0950 & 0.0818\\
Classical tanh normalised & 0.0911 & 0.0789\\
Classical Fourier normalised & 0.1079 & 0.0818\\
Classical tanh raw & 0.0845 & 0.0747\\
Classical Fourier raw & 0.0905 & 0.0745\\\bottomrule\end{tabular}
\end{table}
\begin{figure}[pos=htbp]
\centering
\includegraphics[width=0.4\linewidth]{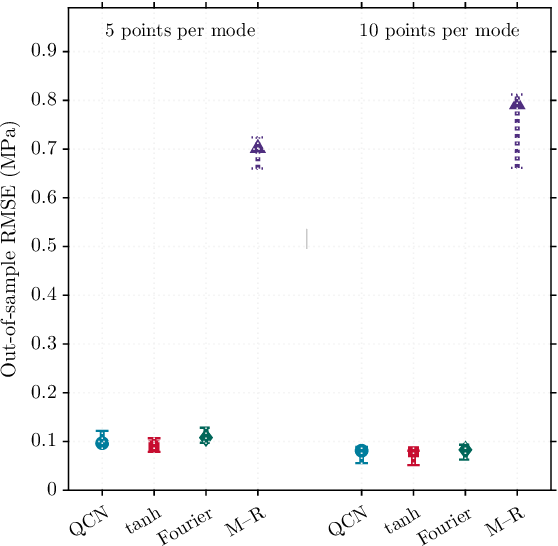}
\caption{Sparse-data validation across five reproducible training subsets. Symbols indicate the median excluded-point nominal-stress RMSE for five or ten training measurements per loading mode, and vertical intervals indicate the 25th-75th percentile range across data splits. All models use the same subsets within each experiment. }
\label{fig:sparse}
\end{figure}
Figure~\ref{fig:sparse} summarises the variation of excluded-point errors over the five sparse-data splits. Although the selected constitutive models reproduce the broad stress-stretch trends with very few measurements, the sparse experiment is predominantly a test of interpolation: endpoints are included in the training subset. This distinction is important when comparing sparse fits with completely excluded deformation-mode predictions, which test a more demanding form of constitutive transfer.

\begin{figure}[pos=htbp]
\centering
\includegraphics[width=0.8\linewidth]{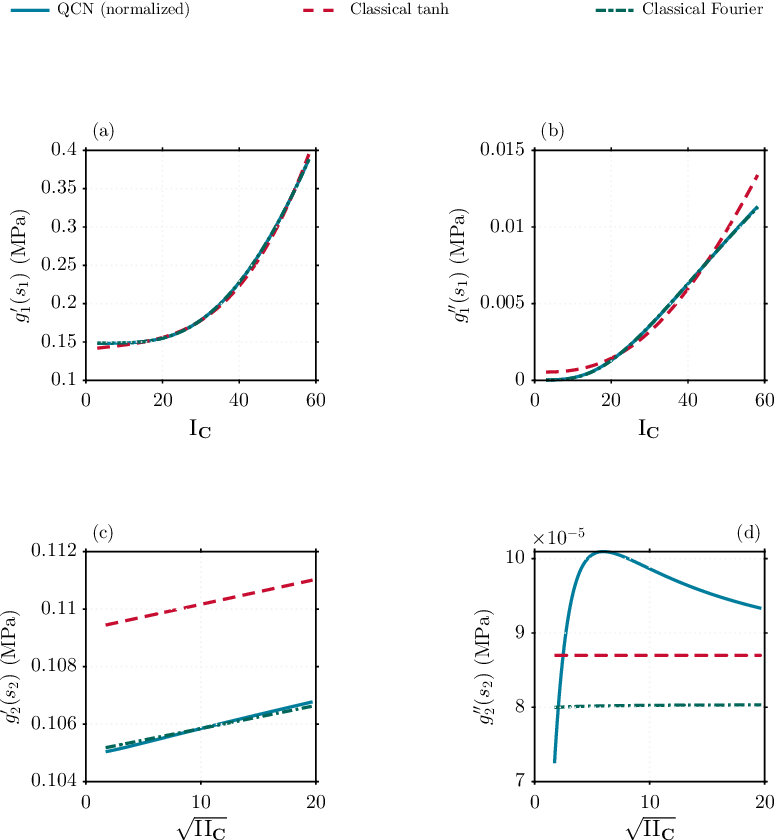}
\caption{Learned first and second derivatives of the scalar constitutive potentials for the selected normalized quantum and classical feature models. The functions are shown over the invariant ranges visited by the experimental deformation states. }
\label{fig:curvature}
\end{figure}

The derivatives $g_1'$ and $g_2'$ show how the network distributes the experimentally observed nonlinear stiffening between the two invariant contributions. Figure \ref{fig:curvature} compares learned scalar slopes and curvatures on the sampled invariant ranges. For raw encoding, $g_1''$ may develop sharp positive peaks that produce abrupt changes in the associated nominal-stress response. Normalised encoding produces smoother scalar contributions in the illustrated selected model, while maintaining the strict non-negativity of curvature imposed by \eqref{eq:curvature}. A polyconvex energy is therefore compatible with localized stress variations; the guarantee concerns convexity in the polyconvex variables, not smoothness or monotonicity of the measured stress along every finite-deformation path.
The numerical admissibility checks return reference-state and objectivity residuals close to numerical precision, and sampled rank-one curvatures consistent with Proposition \ref{prop:main}. Major symmetry of the exact material tangent follows analytically from the differentiable energy. Increasing quadrature order provides a check that the reported stress values are not controlled by integration error. The primary source of uncertainty in the current experiments is instead optimisation variability and the limited determination of invariant contributions by sparse or incomplete loading protocols.

\section{Discussion}\label{sec:discussion}
The proposed model differs from an unconstrained quantum regressor in that the circuit never directly defines an arbitrary stored-energy value. Its bounded outputs parametrise positive curvature functions; integration and reference-state correction then produce an energy satisfying the required mechanical conditions for all trainable parameter values. This separation of trainable representation from mathematical admissibility is the principal methodological contribution. It also differs from a quantum network that predicts only positive coefficients of a fixed polyconvex basis: in the present construction, the quantum features shape the deformation-dependent nonlinear constitutive functions themselves.
The experimental results provide evidence of practical feasibility but also define the limits of the claims. The normalised QCN accurately captures simultaneous multiaxial measurements, and selected runs achieve strong excluded-mode predictions. Accordingly, the present observations should be interpreted as evidence for a viable class of quantum-parametrised energies. 

The invariant decomposition also creates identifiability challenges. When only stress observations along a small number of constrained deformation paths are available, different pairs of scalar potentials may produce nearly indistinguishable stresses on the training paths but diverge elsewhere. The broad spread of cross-mode QCN predictions and the near-overlap of several fitted multiaxial curves are consistent with this explanation, although the current experiments do not by themselves uniquely identify its cause. Additional deformation paths, more informative training designs and more systematic optimisation studies would be needed to quantify the non-uniqueness of invariant contributions.
Reference-normalised encoding is a useful intervention because the first invariant spans a considerably wider numerical range than a typical circuit rotation angle, particularly during large uniaxial stretches. Mapping the invariant to a bounded input reduces rapid oscillations of quantum features across the experimental domain while leaving the analytical positivity construction unchanged. The improvement observed for normalised QCN is substantial. However, normalization also changes classical feature behaviour; its value is therefore an encoding-and-conditioning result rather than an isolated quantum result. 

\section{Conclusions}\label{sec:conclusions}
We introduced a quantum-parametrised hyperelastic energy in which a compact two-qubit feature map determines the curvature of scalar constitutive potentials. Integrating strictly positive learned curvatures and applying reference-state corrections yields an objective, isotropic, non-negative and polyconvex stored energy, with stress-free reference conditions guaranteed independently of the training outcome. Unlike fixed-basis coefficient models, the network directly modifies the deformation dependence of the energy.

Using Treloar's multiaxial rubber measurements, the normalised QCN achieved a pooled simultaneous fitting RMSE of 0.069 MPa, compared with 0.168 MPa for raw encoding. With only five or ten measured stresses per deformation mode, median withheld-point errors across five splits were 0.097 and 0.082 MPa. Selected models also transferred successfully between some completely untrained deformation modes, although strong sensitivity across optimisation starts limits claims of reproducible superiority. Compact classical feature networks remained competitive. The study therefore establishes a mechanically admissible, experimentally calibrated quantum constitutive representation. Its main outcome is a general architectural principle: trainable quantum functions can be placed within a constitutive construction that guarantees polyconvexity, while experimental performance and limitations are evaluated independently and transparently.

\appendix
\section{Additional cross-mode predictions}
\label{app:crossmodeFigures}
The plots below complete the cross-mode comparison in Section~\ref{sec:results} and show how the normalized QCN predictions change across independent optimization starts.

\begin{figure}[pos=htbp]
\centering
\includegraphics[width=0.84\linewidth]{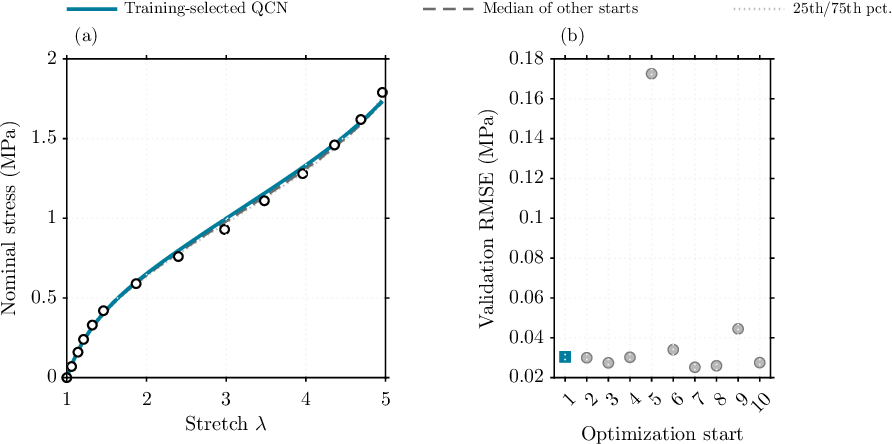}

\caption{Sensitivity of cross-mode predictions for pure shear
to optimization initialization for the normalized QCN.
(a) Predicted nominal stress-stretch response of the model
selected by the minimum training objective, compared with
the pointwise median and 25th-75th percentiles of predictions
obtained from alternative optimization starts. Open symbols
represent experimental measurements reserved for validation.
(b) Validation RMSE for each optimization start, with the
training-selected solution highlighted. }

\label{fig:multistartPS}
\end{figure}

\begin{figure}[pos=htbp]
\centering
\includegraphics[width=0.84\linewidth]{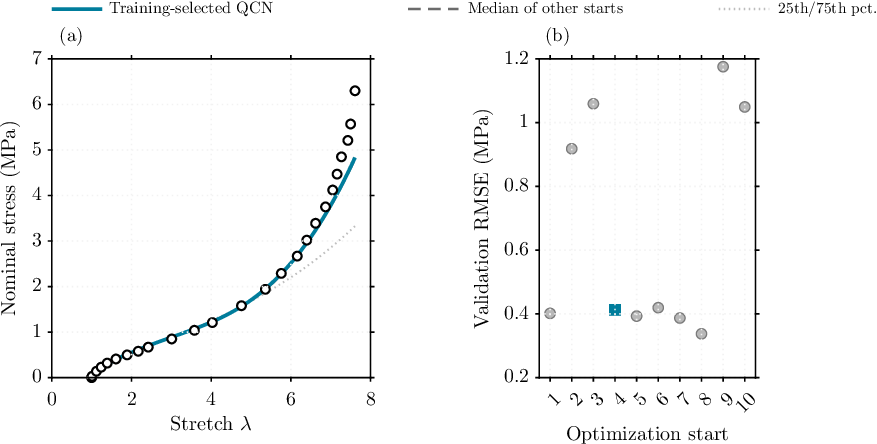}

\caption{Sensitivity of cross-mode predictions for uniaxial
tension to optimization initialization for the normalized QCN.
(a) Predicted nominal stress-stretch response of the model
selected by the minimum training objective, compared with
the pointwise median and 25th-75th percentiles of predictions
obtained from alternative optimization starts. Open symbols
represent experimental measurements reserved for validation.
(b) Validation RMSE for each optimization start, with the
training-selected solution highlighted. }

\label{fig:multistartUT}
\end{figure}

\printcredits

 \bibliographystyle{model1-num-names}
%\bibliographystyle{elsarticle-num}

\bibliography{cas-refs}

\end{document}